\documentclass{appolb}
\usepackage[T1]{fontenc}
\usepackage[utf8]{inputenc}
\usepackage{lmodern}
\usepackage{amsmath,amssymb}
\usepackage{graphicx}
\usepackage[numbers,sort&compress]{natbib}
\usepackage[hidelinks]{hyperref}
\usepackage{orcidlink}

\newcommand{\ep}{\epsilon}
\newcommand{\ci}{\mathrm{i}}

\headauthor{P. Bargie\l{}a}
\headtitle{Towards the mesonic QCD spectrum from the all-loop Bethe--Salpeter kernel}
\makeatletter\def\Out@received{}\makeatother

\begin{document}

\title{Towards the mesonic QCD spectrum\\ from the all-loop Bethe--Salpeter kernel%
\thanks{Presented under the title ``All-loop four-quark Bethe--Salpeter kernel'' at the XVII Quark Confinement and the Hadron Spectrum conference (QCHS 2026), Wroc\l{}aw, Poland, 29 June -- 4 July 2026. Based on Ref.~\cite{Bargiela:2026kernel}.}}

\author{Piotr Bargie\l{}a~\orcidlink{0000-0002-3646-5892}
\address{C.N. Yang Institute for Theoretical Physics, Stony Brook University,\\
Stony Brook, NY 11794-3840, USA, piotr.bargiela@stonybrook.edu\\[3pt]
Higgs Centre for Theoretical Physics, School of Physics and Astronomy,\\
The University of Edinburgh, Edinburgh EH9 3FD, Scotland, UK}}

\maketitle

\begin{abstract}
We analytically calculate the all-loop bare perturbative part of the four-quark Bethe--Salpeter kernel using modern scattering amplitude methods.
We work in massless Quantum Chromodynamics to subleading order in a large number of quark flavors.
This approximation is systematically improvable, preserves asymptotic freedom, and avoids choosing a truncation scheme for the Dyson--Schwinger equations.
We reduce Feynman integrals to master integrals and integrate them into generalized polylogarithms.
We discuss the large-loop behavior and a path to the mesonic spectrum.
\end{abstract}

\section{Introduction}

The hadronic spectrum of Quantum Chromodynamics (QCD) is known numerically, both from lattice simulations~\cite{Durr:2008zz} and from Dyson--Schwinger and Bethe--Salpeter equations~\cite{Eichmann:2016yit}, but not analytically.
In $d_0=2$ dimensions and at leading order in a large number of colors $N_c$, the mesonic spectrum was found by 't~Hooft~\cite{tHooft:1974pnl}.
In $d_0=4$, an analytic spectrum with quarks goes beyond the open Millennium Problem on the mass gap in pure Yang--Mills theory~\cite{Jaffe:2000,OpenAI:2026ym}.
We propose to build on the progress in multi-loop amplitudes~\cite{Bargiela:2021wuy}.
The first step is the all-loop perturbative kernel. These proceedings are fully based on Ref.~\cite{Bargiela:2026kernel}, where it is calculated.

\section{Method}

The mesonic vertex $\Gamma$ satisfies the Bethe--Salpeter equation~\cite{Salpeter:1951sz}
\begin{equation}
\Gamma(q_1,q_2) = \int\! \frac{d^d k}{(2\pi)^d} \, S(k+q_{12}) \, \Gamma(k+q_{12},-k) \, S(k) \, K(q_1,q_2,k) \,,
\label{eq:BS}
\end{equation}
where $q_{12}=q_1+q_2$.
Its eigenvalues $q_{12}^2=(m^{(n)})^2$ are the squared meson masses.
Its inputs, the full quark propagator $S$ and kernel $K$, obey the Dyson--Schwinger equations~\cite{Dyson:1949ha,Schwinger:1951ex}, an infinite coupled tower which has to be truncated in practice, with no parameter controlling the resulting error.
We instead use the transseries~\cite{Ecalle:1981,Dorigoni:2014hea}
\begin{equation}
K = K_{\text{pert}} + K_{\text{nonpert}}
= \sum_{n\geq 0} c_n^{(0)} g^n + \sum_i e^{-\frac{S_i}{g}} \sum_{n\geq 0} c_n^{(i)} g^n + \dots \,,
\label{eq:trans}
\end{equation}
with nonperturbative saddles $S_i$.
The aim is to retrieve $K_{\text{nonpert}}$ from the Borel singularities of the all-loop $K_{\text{pert}}$, which we calculate here.

We work in massless QCD in $d=4-2\ep$ to subleading order in $N_f\to\infty$ with $\lambda = g^2 N_f$ fixed, as used for renormalization group functions~\cite{PalanquesMestre:1983zy,Gracey:1996he}.
This order contains the complete one-loop coefficient~\cite{Gross:1973id,Politzer:1973fx}
\begin{equation}
\beta_0 = -\left( \tfrac{11}{3} N_c - \tfrac{2}{3} N_f \right) < 0
\quad \Rightarrow \quad
N_f < \tfrac{11}{2}\, N_c = 16.5 \,.
\label{eq:beta}
\end{equation}
This upper bound makes our approximation order asymptotically free, while the lower bound $N_f > N_c = 3$ makes $N_f$ the largest parameter.
Unlike at large $N_c$ in $d_0=4$, only finitely many diagram classes contribute.

\section{Calculation}

\begin{figure}[t]
\centering
\includegraphics[width=\textwidth]{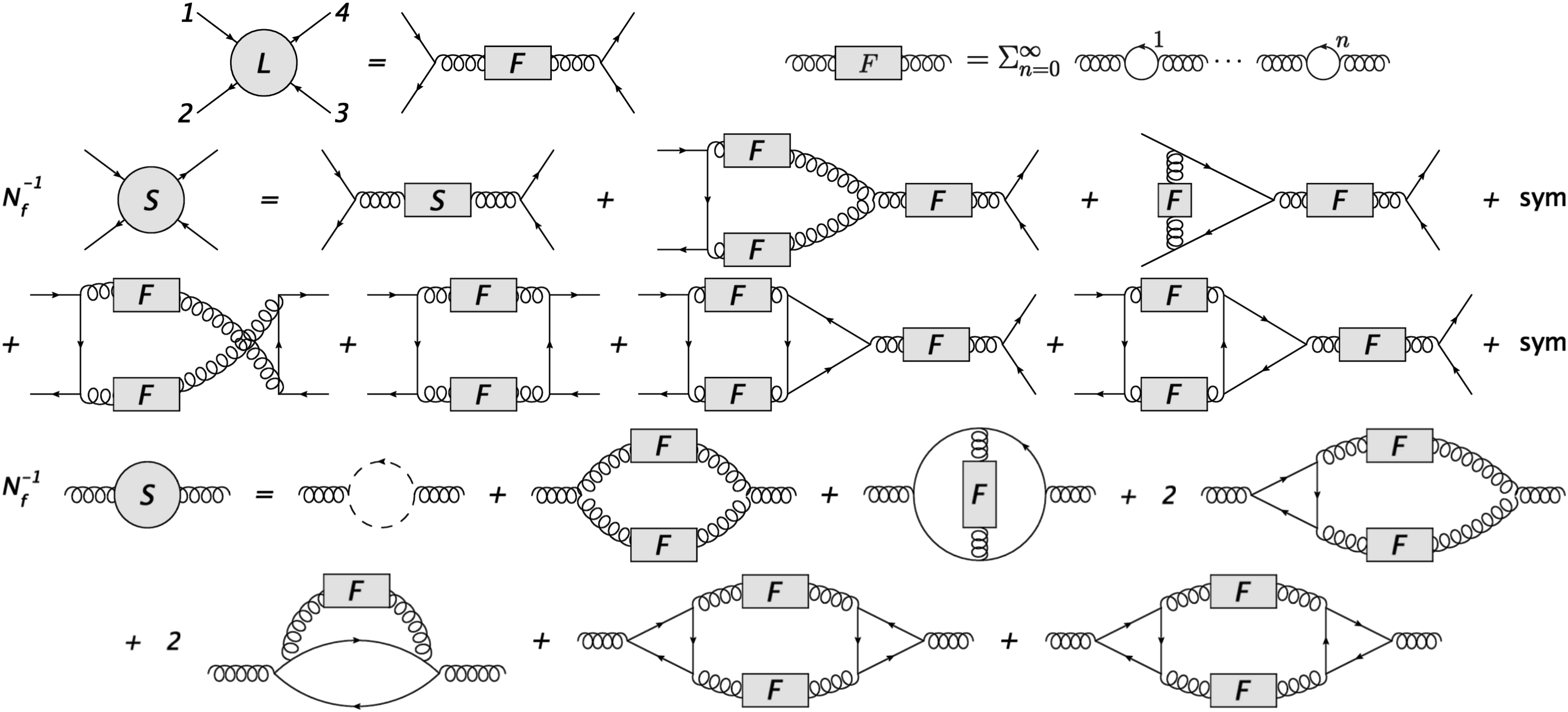}
\caption{Kernel at leading ($L$) and subleading ($S$) order in large $N_f$, with the chain $F$ of $n$ quark loops, and the subleading 1PI gluon propagator (last two rows).}
\label{fig:diag}
\end{figure}

All contributing diagrams are shown in Fig.~\ref{fig:diag}.
They are based on up to two loops for the kernel, and three loops for the gluon propagator.
All-loop dependence enters through the chains of $n$ quark loops, which shift the powers of gluon propagators by $n\ep$.
We decompose the kernel $K_{\text{pert}} = \sum_{c,t,\vec n} r_{c,t,\vec n} \, \mathcal{C}_c \, T_t \, I_{\vec n}$ into 2 color structures $\mathcal{C}_c$, 42 Dirac structures $T_t$, and scalar integrals $I_{\vec n}$, with rational coefficients $r_{c,t,\vec n}$.
We reduce integrals with symbolic propagator powers using integration-by-parts identities~\cite{Tkachov:1981wb,Chetyrkin:1981qh,Laporta:2000dsw} in \texttt{Kira3}~\cite{Lange:2025fba}, choose finite master integrals by dimension shifts~\cite{Tarasov:1996br,Tarasov:1997kx} in \texttt{LiteRed}~\cite{Lee:2013mka}, and integrate them to generalized polylogarithms (GPLs)~\cite{Goncharov:1998kja} in \texttt{HyperInt}~\cite{Panzer:2014caa}.

As an example, consider the planar box in Fig.~\ref{fig:diag}, with two adjacent off-shell quarks ${p_1^2 \neq 0 \neq p_4^2}$. It has six master integrals. With $A_{ti} = \sum_{\text{pol}} T_t^\dagger T_i$ and $b(\ep) = {(2\ep-2)}\,{\Gamma(\ep)}\,{\Gamma(1-\ep)^2}/{[(3-2\ep)\,(4\pi)^{2-\ep}\,\Gamma(2-2\ep)]}$, it yields
\begin{equation}
\begin{split}
\frac{K_{S,6}}{N_f} &= \frac{g^2\lambda}{N_f}
\left( \frac{1}{N_c^2} \, \mathcal{C}_1 + \left( N_c - \frac{2}{N_c} \right) \mathcal{C}_2 \right)
\sum_{n,m=0}^\infty (\lambda\, b(\ep))^{n+m} \\
&\times \frac{\ci\, e^{-\ep\gamma_E}}{(4\pi)^{2-\ep}} \sum_{t,i=1}^{42} (A^{-1})_{ti} \, F_{S,6,i}(\ep,n,m) \, T_t + \mathcal{O}(\ep) \,.
\end{split}
\label{eq:box}
\end{equation}

\section{Results}

The kernel form factors have the structure
\begin{equation}
F_S = \sum_{j=-3}^{0} \ep^j \sum_\alpha a_{j,\alpha}(s,t,u,p_1^2,n,m) \, G_\alpha(s,t,u,p_1^2) + \mathcal{O}(\ep) \,,
\label{eq:FF}
\end{equation}
with rational $a_{j,\alpha}$ and GPLs $G_\alpha$.
All results are given analytically in Ref.~\cite{Bargiela:2026kernel}, and they can be efficiently evaluated numerically with \texttt{PolyLogTools}~\cite{Duhr:2019tlz}.

\begin{figure}[t]
\centering
\includegraphics[width=0.495\textwidth]{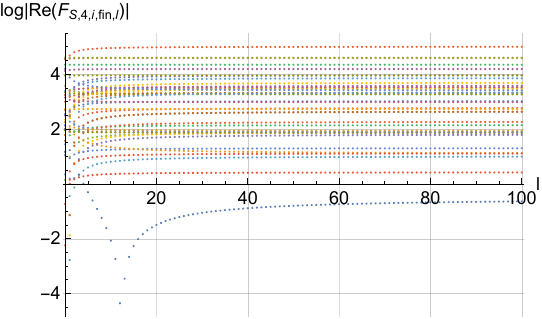}\hfill
\includegraphics[width=0.495\textwidth]{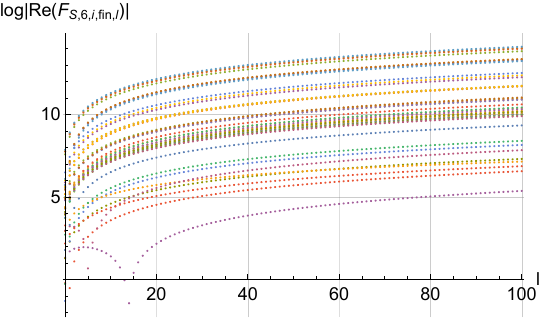}
\caption{Finite part of the 42 form factors~\cite{Bargiela:2026kernel} of quark-vertex triangle (left) and planar box (right) versus loop order $l$ at a representative numerical kinematic probe.}
\label{fig:plots}
\end{figure}

Fig.~\ref{fig:plots} shows their dependence on the loop order $l$.
The quark-vertex triangle $F_{S,4}$ approaches constants, since $l$ enters only through $1/(1+l)$, while the planar box $F_{S,6}$ keeps growing.

\section{Conclusions}

We have presented the analytic all-loop bare four-quark kernel in massless QCD to subleading order in large $N_f$, with no Dyson--Schwinger truncation.
As a byproduct, we obtain the gluon and quark propagators.
The next steps are the kernel renormalization~\cite{PalanquesMestre:1983zy,Gracey:1996he,Antipin:2018zdg}, the resurgence~\cite{Dorigoni:2014hea,Dunne:2025mye} of its nonperturbative part in eq.~\eqref{eq:trans}, and the solution of Bethe--Salpeter eq.~\eqref{eq:BS} for the mesonic spectrum.
Higher orders in $1/N_f$ and valence and sea quark masses can be added to improve the precision of our approximation.

\smallskip
{\small\noindent
Supported by the Swiss National Science Foundation, contract 200020-204200, the ERC grants 101019620 (TOPUP) and 101163627 (AmpBoot), and the ETH Zurich grant ID030943.\par}

{\footnotesize
\setlength{\bibsep}{0pt plus 0.3pt}
\bibliographystyle{apsrev4-2}
\bibliography{references}}

\end{document}